\documentclass[conference,letterpaper]{IEEEtran}
\usepackage[utf8]{inputenc}
\usepackage[T1]{fontenc}
\usepackage{url}
\usepackage{ifthen}
\usepackage{cite}
\usepackage[cmex10]{amsmath}
\usepackage{amssymb,booktabs}
\newtheorem{theorem}{Theorem}
\newtheorem{lemma}[theorem]{Lemma}
\newtheorem{corollary}[theorem]{Corollary}
\newtheorem{construction}{Construction}

\begin{document}
\title{Access-Optimal Centralized Functional Repair at the MSMR Point}
\author{%
  \IEEEauthorblockN{Minhan Gao}
  \IEEEauthorblockA{%
    \strut Faculty of Computer Science and Artificial Intelligence\\
    \strut Shenzhen University of Advanced Technology\\
    \strut Shenzhen\\
    \strut gaominhan@suat-sz.edu.cn
  }
  \and
  \IEEEauthorblockN{Hanxu Hou}
  \IEEEauthorblockA{%
    \strut Faculty of Computer Science and Artificial Intelligence\\
    \strut Shenzhen University of Advanced Technology\\
    \strut Shenzhen\\%
    \strut houhanxu@suat-sz.edu.cn%
  }%
}
\maketitle

\begin{abstract}
We construct a linear scheme for the centralized functional repair of $h$ failed nodes at the minimum-storage multi-node regenerating (MSMR) point for all $1\le h\le k\le d\le n-h$. Our scheme chooses a set of $d$ surviving nodes, each of which reads and directly transmits $h$ of its $\alpha=d-k+h$ symbols, achieving optimal access. Over any finite field of size $q\ge\max\{n\alpha,\binom{n\alpha-2}{k\alpha-1}+1\}$, a deterministic causal rule preserves recovery from any $k$ of the $n$ nodes for every failure sequence. The rule retains at most $nk\alpha^2+\alpha$ field elements between repairs. For fixed redundancy $r=n-k\ge2$, we can choose the field so that each repair takes polynomial time in $n$ and the node size is order-optimal at $\Theta(\log n)$ bits. Compared with linear optimal-access centralized exact repair, this reduces the node size from exponential to logarithmic in $n$ when $d=n-h$, $h<r$ and $n\ge2r$.
\end{abstract}

\section{Introduction}
\label{sec:intro}

Consider a file of $k\alpha$ symbols stored across $n$ nodes using a maximum distance separable (MDS) array code with $\alpha$ symbols per node. When $h$ nodes fail, we can reconstruct the $h\alpha$ lost symbols by downloading all $k\alpha$ symbols stored in any $k$ surviving nodes and recovering the original file.

When several nodes fail, using the same downloaded data to repair all of them may reduce the total repair bandwidth. In centralized multi-node repair (CMR)~\cite{RKV18,ZW19}, the $h$ failed nodes are repaired jointly from $d$ surviving nodes. CMR generalizes single-node repair~\cite{DGWR2010} and differs from cooperative repair~\cite{SH13}, in which the newcomers exchange data. At the minimum-storage multi-node regenerating (MSMR) point, the minimum repair bandwidth is $dh\alpha/(d-k+h)$. In help-by-transfer (HBT) repair, each helper directly transmits the stored symbols it reads. An HBT scheme attaining this bound is access-optimal.

Exact repair restores the lost symbols. For fixed redundancy $r=n-k$, the subpacketization required for linear optimal-access centralized exact repair of any $h$ failed nodes grows at least exponentially in $n$ when $d=n-h$, $1\le h<r$ and $n\ge2r$~\cite{BVK22,WZH25}. Under functional repair, the newcomers may store different symbols as long as any $k$ nodes can recover the file. Although functional-repair codes can have small subpacketization, the number of bits per node also depends on the field size. We therefore measure the node size $L$ in bits.

Without the HBT requirement, fixed fields suffice for arbitrarily many rounds of single-node functional repair~\cite{Wu10} and multi-node wireless broadcast repair~\cite{HSC19}.
For $h=1$, HBT constructions are known for $k=d=n-1$~\cite{Hollmann25} and arbitrary $k$ with $d=n-1$~\cite{full-representation}. The latter construction was extended to general $d$ in~\cite{GSgeneral}. At the minimum-storage regenerating (MSR) point, the field-size bound in~\cite[Appendix~A]{GSgeneral} gives $L=\Theta(\log n)$ for fixed $r$.
For multiple failures, proxy-assisted MSR codes~\cite{SH12,HLSZ18} support HBT repair for $(r,h)=(3,2)$ and $d=n-h$. The probability of successful repair in~\cite{HLSZ18} approaches one as the field size increases, but no explicit field-size bound is given for a prescribed success probability. For $h\mid k$, Mital \emph{et al.}~\cite{MKLG21} gave a functional-repair scheme that uses any $d$ surviving nodes as helpers and succeeds with high probability. The scheme does not satisfy the HBT requirement since each helper transmits random linear combinations of its stored symbols. The extension field used in their construction has degree $\ell\ge(n-h)\alpha$, giving $L=\Omega(n)$ bits.

\begin{table}[t]
\centering
\caption{MSMR and MSR Schemes for Fixed $r=n-k\ge2$, $k\le d\le n-h$}
\label{tab:comparison}
\footnotesize
\setlength{\tabcolsep}{1pt}
\renewcommand{\arraystretch}{1.12}
\begin{tabular*}{\columnwidth}{@{\extracolsep{\fill}}lccccc@{}}
\toprule
Scheme & Parameters & Helpers & HBT & Guarantee & $L$ (bits) \\
\midrule
Wu~\cite{Wu10} & $h{=}1$ & Any $d$ & No & Det., fixed $q$ & $\Theta(\log n)$ \\
HSC~\cite{HSC19} & $h{<}k$ & Any $d$ & No & Fixed $q$ & $O(n)$ \\
HLSZ~\cite{HLSZ18} & $h{=}r{-}1{\le}2$ & All $n{-}h$ & Yes & Prob./round & --- \\
Mital~\cite{MKLG21} & $h\mid k$ & Any $d$ & No & High prob. & $\Omega(n)$ \\
GS~\cite{GSgeneral} & $h{=}1$ & $d$ chosen & Yes & Det., fixed $q$ & $\Theta(\log n)$ \\
Exact~\cite{BVK22,WZH25} & $h{<}r$, $n{\ge}2r$ & All $n{-}h$ & Yes & All $h$-sets & $\ge(r/h)^{\frac{n}{r}-1-\frac{h}{r}}$ \\
\textbf{Ours} & $h{\le}k$ & $d$ chosen & \textbf{Yes} & \textbf{Det., fixed $q$} & $\mathbf{\Theta(\log n)}$ \\
\bottomrule
\end{tabular*}
\end{table}

For fixed $r\ge2$, it remains open whether functional repair of multiple failed nodes can reduce the node size to $\Theta(\log n)$ bits while maintaining optimal access at the MSMR point through arbitrarily many repairs. For $h\ge2$ and $d>k$, repairing the $h$ nodes separately with $d$ helpers each would exceed the MSMR bandwidth. We extend the signal-flow graph framework of~\cite{full-representation,GSgeneral} to repair the $h$ nodes jointly from a common set of downloads.

For all $1\le h\le k\le d\le n-h$, we construct a linear functional-repair scheme with $\alpha=d-k+h$. Given the current failures and the repair history, the scheme specifies $d-k$ helpers. Any $k$ of the other surviving nodes can serve as the remaining helpers. Each of the $d$ helpers reads and directly transmits $h$ symbols, achieving optimal access at the MSMR point. We give an explicit sufficient field-size bound and a deterministic causal repair rule with bounded memory. For fixed $r\ge2$, a suitable field gives polynomial repair time and $L=\Theta(\log n)$ bits. This node size is order-optimal among all MDS array codes with the same redundancy.

\section{Model and Main Results}
\label{sec:model}

For a positive integer $a$, let $[a]=\{1,\ldots,a\}$. Throughout this paper, $1\le h\le k\le d\le n-h$ and $r=n-k$. For $t\ge0$, we call the system state after $t$ repairs \emph{stage $t$} and the next repair \emph{batch $t$}.

Consider a linear encoding of a file $\mathbf m\in\mathbb F_q^B$ across $n$ nodes. At stage $t$, node $i\in[n]$ stores $\mathbf m\cdot\mathbf e_t(i,j)$ for $j\in[\alpha]$, where $\mathbf e_t(i,j)\in\mathbb F_q^B$ is the corresponding \emph{global encoding vector}. The \emph{$(n,k)$ recovery property} requires that any $k$ nodes recover the file at every stage, i.e., that their vectors span $\mathbb F_q^B$.

In batch $t$, given the set $\mathcal F_t$ of $h$ failed nodes, we select a set $H_t\subseteq[n]\setminus\mathcal F_t$ of $d$ helpers. Under HBT repair, we download the symbols indexed by $D_t\subseteq H_t\times[\alpha]$. For each $(x,j)\in\mathcal F_t\times[\alpha]$, we set
\begin{equation}
\mathbf e_{t+1}(x,j)
=
\sum_{(i,p)\in D_t}
b_t(x,j;i,p)\mathbf e_t(i,p),
\label{eq:batch-update}
\end{equation}
where $b_t(x,j;i,p)\in\mathbb F_q$ are the \emph{local encoding coefficients}. For $i\notin\mathcal F_t$ and $j\in[\alpha]$, $\mathbf e_{t+1}(i,j)=\mathbf e_t(i,j)$. The choices of $H_t$, $D_t$ and the coefficients depend only on $\mathcal F_0,\ldots,\mathcal F_t$.

Recovery requires $k\alpha\ge B$. At the minimum-storage point $k\alpha=B$, the bandwidth bound of Rawat \emph{et al.}~\cite{RKV18} for repair from any $d$ surviving nodes also holds when the scheme selects the helpers.

Let $\beta_i$ be the number of symbols transmitted by helper $i\in H_t$. To recover the file from the $h$ newcomers and any set $A\subseteq H_t$ of $k-h$ helpers, it suffices to know the contents of $A$ and the downloads from $H_t\setminus A$. Thus $\sum_{i\in H_t\setminus A}\beta_i\ge B-(k-h)\alpha=h\alpha$. Averaging over $A$ gives
\begin{equation}
\sum_{i\in H_t}\beta_i
\ge
\frac{dh\alpha}{d-k+h}.
\label{eq:bandwidth-bound}
\end{equation}
Since the symbols read by the helpers determine their transmissions, the same bound holds for the total number of symbols read. Thus HBT repair attaining~\eqref{eq:bandwidth-bound} is access-optimal. If each helper transmits $\beta$ symbols, equality in~\eqref{eq:bandwidth-bound} requires $\beta=h\alpha/(d-k+h)$.

\begin{theorem}
\label{thm:main}
Let $1\le h\le k\le d\le n-h$, and set $\alpha=d-k+h$, $\beta=h$, and $B=k\alpha$. Let $q$ be a prime power satisfying
\begin{equation}
q\ge\max\left\{n\alpha,\,\binom{n\alpha-2}{B-1}+1\right\}.
\label{eq:field-bound}
\end{equation}
There exists a linear functional-repair scheme over $\mathbb F_q$ with a fixed initial encoding and a deterministic causal repair rule that preserves the $(n,k)$ recovery property at every stage for every sequence of $h$-node failures. In each repair, the rule selects $d$ surviving nodes, each of which reads and directly transmits $\beta$ stored symbols, thereby achieving the MSMR point with optimal access. The repair rule retains at most $n\alpha B+\alpha$ field elements between repairs and uses $O(n\alpha B)$ field elements during each repair. For fixed redundancy $r=n-k$, each repair requires a polynomial number of field operations in $n$.
\end{theorem}

We measure the \emph{node size} $L=\alpha\log_2 q$ in bits per file, excluding the global encoding vectors shared by files encoded and repaired together.

\begin{corollary}
\label{cor:node-size}
Fix integers $r\ge2$ and $1\le h\le\alpha\le r$. Let $k=n-r$ and $d=k-h+\alpha$. For sufficiently large $n$, we can choose $q$ in Theorem~\ref{thm:main} so that each repair takes deterministic polynomial time in $n$ and
\begin{equation}
\log_2(k+1)\le L\le (r\alpha^2-\alpha)\log_2n+O(1).
\label{eq:logarithmic-size}
\end{equation}
Thus $L=\Theta(\log n)$, which is order-optimal among all MDS array codes with fixed redundancy $r$.
\end{corollary}

\begin{IEEEproof}
Choose $q=2^m$ to be the smallest power of two satisfying~\eqref{eq:field-bound}. Since $\binom{n\alpha-2}{B-1}=\binom{n\alpha-2}{r\alpha-1}=\Theta(n^{r\alpha-1})$ and $r\alpha-1\ge1$, we have $m=(r\alpha-1)\log_2 n+O(1)$, giving the upper bound on $L=\alpha m$. Since $m=O(\log n)$, each field operation takes $\operatorname{poly}(\log n)$ bit operations. Thus, by Theorem~\ref{thm:main}, each repair takes deterministic polynomial time in $n$.

For any $(n,k)$ MDS array code over a node alphabet of size $Q$, puncturing $r-2$ nodes leaves $Q^k$ codewords of length $k+2$ and minimum distance $3$. The Hamming bound gives $1+(k+2)(Q-1)\le Q^2$, i.e., $Q\ge k+1$. Thus $L=\log_2 Q\ge\log_2(k+1)$.
\end{IEEEproof}

For $d=n-h$, $1\le h<r$ and $n\ge2r$, consider linear optimal-access centralized exact repair of any $h$ failed nodes. Since the helper set is unique, the subpacketization bound in~\cite[Theorem~3]{WZH25} applies for $h\ge2$. Together with the single-node bound in~\cite{BVK22}, it gives at least $(r/h)^{n/r-1-h/r}$ symbols per node and hence at least as many bits. In our construction, $\alpha=r$, and Corollary~\ref{cor:node-size} gives a node size of at most $(r^3-r)\log_2 n+O(1)$ bits. Thus for fixed $r$, functional repair reduces the node size from exponential to logarithmic in $n$.

\section{Batch Repair Construction}
\label{sec:construction}

In our construction, all $d$ helpers transmit symbols in the same $h$ positions. Thus $D_t=H_t\times P_t$ for some $P_t\subseteq[\alpha]$ of size $h$.

\subsection{Label Updates and Helper Selection}

We call the coordinate indices in $[\alpha]$ \emph{labels}. At stage $t$, we assign label $p$ to node $g_t(p)$ by an injection $g_t:[\alpha]\to[n]$ and maintain a strict total order $\prec_t$ on $[\alpha]$.

\begin{construction}
\label{cons:batch-repair}
Fix an arbitrary injection $g_0:[\alpha]\to[n]$ and a strict total order $\prec_0$ on $[\alpha]$. For $t\ge0$, given $g_t$, $\prec_t$, and $\mathcal F_t$, define $P_t$, $g_{t+1}$, $\prec_{t+1}$, and $H_t$ as follows.
\begin{enumerate}
\item Let $A_t=\{p\in[\alpha]:g_t(p)\in\mathcal F_t\}$ and let $T_t$ consist of the last $h-|A_t|$ labels in $[\alpha]\setminus A_t$ under $\prec_t$. Set $P_t=A_t\cup T_t$.
\item Let $g_{t+1}:[\alpha]\to[n]$ be any injection satisfying
\[
\begin{aligned}
g_{t+1}(T_t)&=\mathcal F_t\setminus g_t(A_t),\\
g_{t+1}(p)&=g_t(p),\qquad p\notin T_t.
\end{aligned}
\]
\item Let $\prec_{t+1}$ be any strict total order on $[\alpha]$ in which all labels in $P_t$ precede those outside $P_t$ and the labels outside $P_t$ retain their relative order under $\prec_t$.
\item Choose any $K_t\subseteq[n]\setminus\operatorname{im}(g_{t+1})$ of size $k$ and set
\[
H_t=\bigl(\operatorname{im}(g_{t+1})\setminus\mathcal F_t\bigr)\cup K_t.
\]
\end{enumerate}
\end{construction}

Since $\alpha\ge h$, $T_t$ in Step~1 always exists and we obtain $|P_t|=h$. The $h-|A_t|$ nodes in $\mathcal F_t\setminus g_t(A_t)$ lie outside $\operatorname{im}(g_t)$. Thus any bijection from $T_t$ onto these nodes gives an injection satisfying the conditions in Step~2, with $g_{t+1}(P_t)=\mathcal F_t$. For each $p\in P_t$, we say that node $g_{t+1}(p)$ uses label $p$ in batch $t$.

Since $g_{t+1}(P_t)=\mathcal F_t$, exactly $\alpha-h=d-k$ nodes in $\operatorname{im}(g_{t+1})$ survive. Step~4 selects all of them and any $k$ of the remaining $n-\alpha\ge k$ surviving nodes. In~\cite[Construction~1]{GSgeneral}, the recency order of all $n$ nodes determines both the label update and the helper selection. Here we maintain an order only on the $\alpha$ labels. For $h=1$, the helper selection in~\cite{GSgeneral} is a special case of Step~4.

Each helper reads and directly transmits the $h$ symbols indexed by $P_t$, attaining~\eqref{eq:bandwidth-bound} with optimal access. We use these $dh$ symbols to generate all $h\alpha$ newcomer symbols according to~\eqref{eq:batch-update}.

For a deterministic implementation of Construction~\ref{cons:batch-repair}, take the increasing bijection from $T_t$ to $\mathcal F_t\setminus g_t(A_t)$ with respect to the natural order on both sets. Use the natural order within $P_t$ and take the $k$ smallest eligible indices for $K_t$. Given $\mathcal F_t$, the pair $(g_t,\prec_t)$ then determines $D_t$ and $(g_{t+1},\prec_{t+1})$.

\begin{lemma}
\label{lem:batch-labels}
Let $0\le u<t$ and fix a label $p\in P_u\cap P_t$. If $g_{u+1}(p)\ne g_{t+1}(p)$, then $\bigcup_{s=u}^{t}P_s=[\alpha]$.
\end{lemma}

\begin{IEEEproof}
Suppose that there exists some $p'\in[\alpha]$ such that $p'\notin\bigcup_{s=u}^{t}P_s$. Since $p\in P_u$, we have $p\prec_{u+1}p'$. For $u<s<t$, if $p\in P_s$, then $p\prec_{s+1}p'$. Otherwise, the relative order of $p$ and $p'$ is unchanged. Therefore, $p\prec_s p'$ for all $u<s\le t$.

Since $g_{u+1}(p)\ne g_{t+1}(p)$, there exists $u<s\le t$ such that $g_{s+1}(p)\ne g_s(p)$. Thus $p\in T_s$ by the construction. As $p'\notin A_s$ and $p\prec_s p'$, the definition of $T_s$ gives $p'\in T_s\subseteq P_s$, which is a contradiction.
\end{IEEEproof}

\subsection{Signal-Flow Graph}

Following~\cite{full-representation}, we use a signal-flow graph to show that the downloads in Construction~\ref{cons:batch-repair} suffice for recovery after every repair.

Let $s_b$ denote the vertex corresponding to the $b$-th file symbol and $v_t(i,j)$ the vertex corresponding to the $j$-th symbol stored in node $i$ at stage $t$.

Initially, we introduce $B$ file vertices and $n\alpha$ coordinate vertices, with edges
$s_b\to v_0(i,j)$, $b\in[B]$, $(i,j)\in[n]\times[\alpha]$.
In batch $t$, we retain all existing vertices and edges. For each $(x,j)\in\mathcal F_t\times[\alpha]$, we add a new vertex $v_{t+1}(x,j)$ and the edges $v_t(i,p)\to v_{t+1}(x,j)$, $(i,p)\in D_t$. For each surviving node $i$, we set $v_{t+1}(i,j)=v_t(i,j)$ for all $j\in[\alpha]$.

A \emph{linking} of size $m$ to a set $I$ of coordinate vertices consists of $m$ vertex-disjoint directed paths from distinct file vertices to distinct vertices in $I$.

\section{Recovery Linking}
\label{sec:linking}

Fix a sequence of $T$ repairs and a set $K$ of $k$ nodes at stage $T$. We call the $k\alpha$ vertices $v_T(i,j)$ with $i\in K$ and $j\in[\alpha]$ the \emph{terminal vertices}. A \emph{vertex cut} $C$ is a set of vertices meeting every directed path from a file vertex to a terminal vertex. We allow $C$ to contain file vertices and terminal vertices. By Menger's theorem for directed graphs, the maximum size of a linking to the terminal vertices equals the minimum size of such a cut. It therefore suffices to show that $|C|\ge B$ for every $C$.

Fix a vertex cut $C$. If $C$ contains all $B$ file vertices, then $|C|\ge B$. We therefore assume that at least one file vertex lies outside $C$. After deleting $C$, let $S_C$ be the set of vertices reachable from the remaining file vertices by directed paths, including paths of length zero. Since $C$ is a cut, no terminal vertex belongs to $S_C$.

Let $\mathcal L$ consist of all batches $t$ with $v_t(i,p)\in S_C$ for some $(i,p)\in D_t$, and let $\mathcal R$ consist of the remaining batches. Every $v_0(i,j)$ lies in $S_C\cup C$, since it has an incoming edge from every file vertex. For $t\in\mathcal L$, some $v_t(i,p)\in S_C$ with $(i,p)\in D_t$ has an edge to every $v_{t+1}(x,j)$ with $x\in\mathcal F_t$ and $j\in[\alpha]$. Thus all these newcomer vertices also lie in $S_C\cup C$.

Now consider a terminal vertex or a vertex $v_t(i,p)$ with $t\in\mathcal R$ and $(i,p)\in D_t$. In either case the vertex lies outside $S_C$. Consequently, it must belong to $C$ if it was created at stage $0$ or in a batch of $\mathcal L$.

A surviving node may transmit the same stored symbol in several batches of $\mathcal R$. To avoid double counting, for $0\le t\le T$, let $C_t$ be the set of distinct vertices of $C$ downloaded in batches $s\in\mathcal R$ with $s<t$. We also record the nodes that failed and the labels that were used in these batches by setting
\[
\mathcal U_t=\bigcup_{\substack{s\in\mathcal R\\s<t}}\mathcal F_s,
\qquad
M_t=\bigcup_{\substack{s\in\mathcal R\\s<t}}P_s.
\]

For each $t\in\mathcal R$ and $p\in P_t$, let
\[
V_t(p)=\{v_t(i,p):i\in H_t\}\cap(C_{t+1}\setminus C_t).
\]
To obtain a lower bound on $|C_{t+1}\setminus C_t|$, we consider the nodes in $\mathcal F_t\setminus\mathcal U_t$ that use labels in $M_t$.

\begin{lemma}
\label{lem:compensation}
Let $t\in\mathcal R$ and $p\in P_t\cap M_t$ satisfy $g_{t+1}(p)\in\mathcal F_t\setminus\mathcal U_t$. Then $|V_t(p)|\ge\alpha-|M_{t+1}|$.
\end{lemma}

\begin{IEEEproof}
Let $u$ be the last batch in $\mathcal R$ before $t$ in which $p$ is used. Since $g_{u+1}(p)\in\mathcal F_u\subseteq\mathcal U_t$ and $g_{t+1}(p)\notin\mathcal U_t$, Lemma~\ref{lem:batch-labels} gives $\bigcup_{s=u}^{t}P_s=[\alpha]$.

For each $p'\in[\alpha]\setminus M_{t+1}$, let $y=g_{t+1}(p')$. We show that $v_t(y,p)\in V_t(p)$. Since $p'\notin P_t$, we have $y\in\operatorname{im}(g_{t+1})\setminus\mathcal F_t\subseteq H_t$ by Step~4 of Construction~\ref{cons:batch-repair}. Thus $(y,p)\in D_t$.

Let $b$ be the last batch among $u,\ldots,t$ in which $p'$ is used. By the definition of $M_{t+1}$, we have $p'\notin P_s$ for every $s\in\mathcal R$ with $s\le t$. Thus $b\in\mathcal L$ and, since $u,t\in\mathcal R$, $u<b<t$. By the choice of $b$, $p'\notin P_s=A_s\cup T_s$ for $b<s\le t$. It follows from Steps~1 and~2 that $g_{b+1}(p')=y$ and that $y$ survives throughout batches $b+1,\ldots,t$. Since $y\in\mathcal F_b$, the vertex $v_t(y,p)=v_{b+1}(y,p)$ was created in batch $b\in\mathcal L$. It is downloaded in batch $t\in\mathcal R$ and thus belongs to $C_{t+1}$.

Suppose that $v_t(y,p)\in C_t$. Then $v_s(y,p)=v_t(y,p)$ for some $s\in\mathcal R$ with $s<t$ and $(y,p)\in D_s$. Since $p\in P_s$, the choice of $u$ gives $s\le u<b$, contradicting the fact that $v_t(y,p)$ was created in batch $b$. Thus $v_t(y,p)\in V_t(p)$.

Since $g_{t+1}$ is injective, the $\alpha-|M_{t+1}|$ choices of $p'$ give distinct vertices $v_t(y,p)$ in $V_t(p)$, proving the bound.
\end{IEEEproof}

\emph{Remark:} While each repair in~\cite{GSgeneral} uses only one label, a batch here may use both new and previously used labels. For the latter, some downloaded vertices may already belong to $C_t$. Lemma~\ref{lem:compensation} accounts for the additional cut vertices needed to establish the recovery linking condition below.

\begin{theorem}
\label{thm:recovery-linking}
For every finite sequence of failures and every set $K$ of $k$ nodes at the final stage, there exists a linking of size $B$ to the terminal vertices in the signal-flow graph generated by Construction~\ref{cons:batch-repair}.
\end{theorem}

\begin{IEEEproof}
It remains to show that $|C|\ge B$ when at least one file vertex lies outside $C$.

For any $i\notin\mathcal U_t$ and $p\in[\alpha]$, the vertex $v_t(i,p)$ was created either at stage $0$ or in a batch of $\mathcal L$ and thus belongs to $S_C\cup C$. Moreover, if $p\notin M_t$, then $v_t(i,p)\notin C_t$ for every $i\in[n]$.

In particular, for $i\in K\setminus\mathcal U_T$ and $p\in[\alpha]\setminus M_T$, we have $v_T(i,p)\in C\setminus C_T$, since no terminal vertex belongs to $S_C$. It follows that
\[
\begin{aligned}
|C|&\ge |C_T|+|K\setminus\mathcal U_T|(\alpha-|M_T|)\\
&\ge |C_T|+(k-|\mathcal U_T|)(\alpha-|M_T|).
\end{aligned}
\]
To show that the right-hand side is at least $B=k\alpha$, we prove by induction on $t$ that, for $0\le t\le T$,
\begin{equation}
|C_t|+(k-|\mathcal U_t|)(\alpha-|M_t|)\ge k\alpha.
\label{eq:cut-invariant}
\end{equation}

Equality holds at $t=0$ since $C_0=\mathcal U_0=M_0=\varnothing$. Suppose that~\eqref{eq:cut-invariant} holds at stage $t<T$. If $t\in\mathcal L$, the unions defining $C_t$, $\mathcal U_t$, and $M_t$ are unchanged at stage $t+1$ since they range only over batches in $\mathcal R$. Thus~\eqref{eq:cut-invariant} also holds at stage $t+1$.

Now suppose that $t\in\mathcal R$ and let
\[
\begin{aligned}
\delta_t&=|P_t\setminus M_t|=|M_{t+1}|-|M_t|,\\
\nu_t&=|\mathcal F_t\setminus\mathcal U_t|
=|\mathcal U_{t+1}|-|\mathcal U_t|.
\end{aligned}
\]
Since $D_t=H_t\times P_t$, the union of $V_t(p)$ over $p\in P_t$ is $C_{t+1}\setminus C_t$. These sets are pairwise disjoint because distinct coordinate indices correspond to distinct vertices. Thus
\[
|C_{t+1}\setminus C_t|=\sum_{p\in P_t}|V_t(p)|.
\]

Fix a label $p\in P_t\setminus M_t$. Since no earlier batch in $\mathcal R$ uses $p$, we have $v_t(i,p)\notin C_t$ for every $i\in H_t$. For $i\in H_t\setminus\mathcal U_t$, we also have $v_t(i,p)\in S_C\cup C$. As $t\in\mathcal R$, these vertices lie outside $S_C$ and thus belong to $V_t(p)$. For each of the $\delta_t$ labels in $P_t\setminus M_t$, we obtain
\[
\begin{aligned}
|V_t(p)|&\ge |H_t\setminus\mathcal U_t|\ge d-|\mathcal U_t|\\
&=k-|\mathcal U_t|+\alpha-h\\
&\ge k-|\mathcal U_t|+\alpha-|M_{t+1}|,
\end{aligned}
\]
where the last inequality follows from $P_t\subseteq M_{t+1}$ and $|P_t|=h$.

For the labels in $P_t\cap M_t$, consider the set
\[
Q_t=\{p\in P_t\cap M_t:g_{t+1}(p)\in\mathcal F_t\setminus\mathcal U_t\}.
\]
For each $p\in Q_t$, Lemma~\ref{lem:compensation} gives $|V_t(p)|\ge\alpha-|M_{t+1}|$.

Since $g_{t+1}$ maps $P_t$ bijectively onto $\mathcal F_t$, the $\nu_t$ nodes in $\mathcal F_t\setminus\mathcal U_t$ use distinct labels in $P_t$. Each of these labels lies in either $P_t\setminus M_t$ or $Q_t$, which gives $\nu_t\le\delta_t+|Q_t|$.

Combining the two bounds, we obtain
\[
\begin{aligned}
|C_{t+1}\setminus C_t|
&\ge\sum_{p\in P_t\setminus M_t}|V_t(p)|
+\sum_{p\in Q_t}|V_t(p)|\\
&\ge \delta_t(k-|\mathcal U_t|+\alpha-|M_{t+1}|)\\
&\quad+|Q_t|(\alpha-|M_{t+1}|)\\
&\ge \delta_t(k-|\mathcal U_t|)\\
&\quad+\nu_t(\alpha-|M_{t+1}|)\\
&=(k-|\mathcal U_t|)(\alpha-|M_t|)\\
&\quad-(k-|\mathcal U_{t+1}|)(\alpha-|M_{t+1}|).
\end{aligned}
\]

Since $|C_{t+1}|=|C_t|+|C_{t+1}\setminus C_t|$, the induction hypothesis gives~\eqref{eq:cut-invariant} at stage $t+1$. Taking $t=T$ yields $|C|\ge k\alpha=B$.
\end{IEEEproof}

\section{Constructive Linear Representation}
\label{sec:realization}

Write $\mathbf e(v_t(i,j))=\mathbf e_t(i,j)$. A set $I$ of current coordinate vertices is \emph{independent in the graph} if there exists a linking of size $|I|$ to $I$. The resulting gammoid has rank $B$ by Theorem~\ref{thm:recovery-linking}, since there are only $B$ file vertices. Following~\cite{full-representation}, we maintain a \emph{full linear representation}, i.e., the vectors $(\mathbf e(v))_{v\in I}$ are linearly independent if and only if $I$ is independent in the graph.

At stage $0$, every set of at most $B$ coordinate vertices is independent in the graph. Thus for $q\ge n\alpha$, the columns of a $B\times n\alpha$ Vandermonde matrix with distinct evaluation points give a full linear representation. As in~\cite[Section~V]{GSgeneral}, we choose the newcomer vectors one at a time.

\begin{lemma}
\label{lem:batch-realization}
Suppose that the global encoding vectors at stage $t$ give a full linear representation. Let $K_h=\binom{n\alpha-2}{B-1}$. If $q>K_h$, we can successively choose the local encoding coefficients in batch $t$ such that the global encoding vectors at stage $t+1$ also give a full linear representation.
\end{lemma}

\begin{IEEEproof}
Let $D=\{v_t(i,p):(i,p)\in D_t\}$ be the set of vertices corresponding to the downloaded symbols. Fix an ordering $y_1,\ldots,y_{dh}$ of the vertices in $D$ and an ordering $u_1,\ldots,u_{h\alpha}$ of the newcomer vertices. We order the elements of $\mathbb F_q$ lexicographically by their coordinates in a fixed basis over the prime field. Let $X_0$ be the set of surviving coordinate vertices and let $X_\ell=X_{\ell-1}\cup\{u_\ell\}$ for $\ell\in[h\alpha]$. Note that $D\subseteq X_0$ since all helper nodes survive. At stage $t+1$, any path containing a newcomer vertex must end at that vertex. Thus the linkings to subsets of $X_0$ are precisely those at stage $t$. By the assumption of the lemma, the vectors on $X_0$ give a full linear representation.

Since $n-h\ge k$, we can choose $k$ surviving nodes. By Theorem~\ref{thm:recovery-linking}, the $B$ coordinate vertices of these nodes are independent in the graph, and their corresponding vectors are also linearly independent. Since $X_0\subseteq X_\ell$, both the gammoid and the vector matroid on $X_\ell$ have rank $B$ for every $\ell\in[h\alpha]$.

Fix $\ell\in[h\alpha]$ and suppose that the vectors on $X_{\ell-1}$ give a full linear representation. Since every independent set is contained in a basis of size $B$, it suffices to show that a $B$-subset of $X_\ell$ is independent in the graph if and only if the corresponding vectors are linearly independent. By the induction hypothesis, we need only consider sets of the form $A\cup\{u_\ell\}$, where $A$ is an independent $(B-1)$-subset of $X_{\ell-1}$.

For such a set $A$, let $W_A$ denote the span of the vectors corresponding to $A$. The set $A\cup\{u_\ell\}$ is independent in the graph if and only if $A\cup\{y\}$ is independent in the graph for some $y\in D\setminus A$. Indeed, given a linking of size $B$ to $A\cup\{u_\ell\}$, deleting the last edge $y\to u_\ell$ of the path ending at $u_\ell$ gives a linking of size $B$ to $A\cup\{y\}$, where $y\notin A$ by vertex-disjointness. Conversely, given a linking of size $B$ to $A\cup\{y\}$, we can extend the path ending at $y$ by the edge $y\to u_\ell$, since none of the paths contains $u_\ell$.

By the induction hypothesis, $A\cup\{u_\ell\}$ is therefore independent in the graph if and only if $\mathbf e(y)\notin W_A$ for some $y\in D$. If $A\cup\{u_\ell\}$ is dependent in the graph, all the downloaded vectors lie in $W_A$. Thus $\mathbf e(u_\ell)\in W_A$ by~\eqref{eq:batch-update}, and the corresponding vectors are also linearly dependent.

For each $A$ such that $A\cup\{u_\ell\}$ is independent in the graph, let $j_A=\max\{j\in[dh]:\mathbf e(y_j)\notin W_A\}$. We use $j_A$ to choose $b_{\ell,1},\ldots,b_{\ell,dh}$ such that $\mathbf e(u_\ell)\notin W_A$ for all such $A$.

Let $\mathbf w_0=\mathbf 0$ and let
\[
\mathbf w_j=\sum_{i=1}^{j}b_{\ell,i}\mathbf e(y_i),
\qquad j\in[dh],
\]
where $b_{\ell,j}$ is the local encoding coefficient corresponding to the edge $y_j\to u_\ell$. Then $\mathbf w_{dh}=\mathbf e(u_\ell)$ by~\eqref{eq:batch-update}.

For each such $A$, since $\mathbf e(y_j)\in W_A$ for all $j>j_A$, we have
\[
\mathbf e(u_\ell)
=\mathbf w_{j_A}+\sum_{j=j_A+1}^{dh}b_{\ell,j}\mathbf e(y_j)
\in\mathbf w_{j_A}+W_A.
\]
Thus, to obtain $\mathbf e(u_\ell)\notin W_A$, it suffices to choose $b_{\ell,j_A}$ such that $\mathbf w_{j_A}\notin W_A$.

Suppose that $b_{\ell,1},\ldots,b_{\ell,j-1}$ have been chosen. We choose $b_{\ell,j}$ such that for every $A$ with $j_A=j$, we have
\begin{equation}
\mathbf w_j=\mathbf w_{j-1}+b_{\ell,j}\mathbf e(y_j)\notin W_A.
\label{eq:batch-partial}
\end{equation}
Since $y_j\in X_{\ell-1}$, $y_j\notin A$ and $|X_{\ell-1}|\le n\alpha-1$, the number of such sets $A$ is at most
\[
\binom{|X_{\ell-1}|-1}{B-1}
\le\binom{n\alpha-2}{B-1}=K_h.
\]
For each such $A$, the vectors on $A$ together with $\mathbf e(y_j)$ form a basis of $\mathbb F_q^B$, since $\mathbf e(y_j)\notin W_A$. We can therefore write $\mathbf w_{j-1}=\mathbf z_A+c_A\mathbf e(y_j)$ uniquely, where $\mathbf z_A\in W_A$ and $c_A\in\mathbb F_q$. It follows that
\[
\mathbf w_j=\mathbf z_A+(c_A+b_{\ell,j})\mathbf e(y_j).
\]
Thus $\mathbf w_j\notin W_A$ if and only if $b_{\ell,j}\ne-c_A$. Each $A$ excludes exactly one value of $b_{\ell,j}$. Since at most $K_h<q$ values are excluded, we choose $b_{\ell,j}$ to be the first element of $\mathbb F_q$ satisfying~\eqref{eq:batch-partial} for every $A$ with $j_A=j$.

After choosing all $dh$ coefficients, we have $\mathbf e(u_\ell)\notin W_A$ for every required $A$, and the vectors on $X_\ell$ give a full linear representation. By induction, the vectors on $X_{h\alpha}$ give a full linear representation at stage $t+1$.
\end{IEEEproof}

For each coefficient $b_{\ell,j}$, we test at most $K_h+1$ field elements in the prescribed order. For each candidate, we enumerate the $(B-1)$-subsets $A$ of $X_{\ell-1}\setminus\{y_j\}$ one at a time. We use Gaussian elimination to test independence, compute $j_A$ and $c_A$ when defined and reject the candidate if $j_A=j$ and it equals $-c_A$. The same $O(B^2)$ field elements can be reused for successive tests. Since $B\le n\alpha$ and $dh\le n\alpha$, the repair rule uses $O(n\alpha B)$ field elements in total, including those for the current encoding vectors, the downloads and the partial sums.

Since there are $h\alpha$ newcomer coordinates and $dh$ coefficients per coordinate, we examine at most $dh^2\alpha K_h(K_h+1)$ sets per repair, counting repetitions. For fixed $r$, this bound is polynomial in $n$ since $h\le\alpha\le r$ and $K_h=\binom{n\alpha-2}{r\alpha-1}$. Thus, each repair requires only a polynomial number of field operations in $n$.

\begin{IEEEproof}[Proof of Theorem~\ref{thm:main}]
Under~\eqref{eq:field-bound}, the Vandermonde initialization and Lemma~\ref{lem:batch-realization} give a full linear representation at every stage. By Theorem~\ref{thm:recovery-linking}, the vectors on any $k$ nodes therefore form a basis of $\mathbb F_q^B$. Construction~\ref{cons:batch-repair} attains~\eqref{eq:bandwidth-bound} with optimal access.

Given $\mathcal F_t$, the deterministic choices in Construction~\ref{cons:batch-repair} and Lemma~\ref{lem:batch-realization} require only $g_t$, $\prec_t$ and the current global encoding vectors. The $n\alpha$ global encoding vectors require $n\alpha B$ field elements. Since $q\ge n\alpha$, we can represent $g_t(p)$ and the rank of $p$ under $\prec_t$ together by one field element for each $p\in[\alpha]$. Thus the repair rule is causal and retains at most $n\alpha B+\alpha$ field elements between repairs.
\end{IEEEproof}

When $d=n-h$, the helper set is unique, and when $d=k$ or $h=k$, an $(n\alpha,B)$ scalar MDS code already allows exact optimal-access repair from any $d$ helpers. For $h<k<d<n-h$, it remains open whether the same guarantees can be achieved for every prescribed set of $d$ helpers.
\clearpage

\IEEEtriggeratref{7}
\bibliographystyle{IEEEtran}
\bibliography{msmr}
\end{document}